\documentclass[final]{anthology-ch} 

\usepackage[dvipsnames]{xcolor}
\usepackage{booktabs}
\usepackage{tcolorbox}
\usepackage{graphicx}
\usepackage{textcomp}
\usepackage{subcaption}

\tcbuselibrary{breakable}

\title{Refining Noisy Textual Modifiers for Cultural Heritage Composed Image Retrieval with Multimodal Large Language Models} 

\author[1]{Fan Xu}[
  orcid=0009-0008-6246-267X
]
\author[1]{Luis A. Leiva}[
  orcid=0000-0002-5011-1847
]
 
\affiliation{1}{Department of Computer Science, University of Luxembourg, Esch-sur-Alzette, Luxembourg}

\keywords[eng]{composed image retrieval, textual corruptions, robustness, multimodal large language models, cultural heritage collections, digital humanities}

\pubyear{2026}
\pubvolume{1}
\pagestart{1}
\pageend{1}
\paperorder{1}
\conferencename{Proceedings of the Alliance of Digital Humanities Organizations}
\conferenceeditors{}
\doi{00000/00000}  
\customhead{}  

\NewDocumentCommand{\cbox}{O{} +m}{%
  \begin{tcolorbox}[
    breakable,
    colback=white,
    colframe=blue!15!white,
    halign=left,
    valign=center,
    center title,
    coltitle=black,
    fonttitle=\bfseries,
    title={#1}
  ]
    #2
  \end{tcolorbox}%
}

\begin{document}

\maketitle

\begin{abstract}
Digital Humanities (DH) researchers use cultural heritage image collections to compare objects and assemble sources for interpretation. 
Composed Image Retrieval supports this exploration through searching for target images based on a reference image and a textual modifier.  
We investigate target-conditioned modifier refinement and its sensitivity to simulated textual corruptions on the noisy EUFCC-CIR dataset, 
which omits visual context and expresses inappropriate transformations due to the use of a fixed modifier template. 
We obtain better modifiers using a state-of-the-art Multimodal Large Language Model (MLLM) 
that (i)~directly compares the reference image and up to three ground-truth targets, 
(ii)~generates a short instruction describing the essential change, 
and (iii)~reviews linguistic outliers against the sampled images.
Subsequently, textual corruptions are introduced to evaluate the robustness of generated modifiers.
Retrieval models search targets within the image gallery under different corruption conditions. 
We find that generated modifiers alone achieve the strongest performance on both in-distribution and out-of-distribution test splits across three runs,
indicating better alignment with the reference and target images.
We further find that typing corruptions usually have a small impact on performance.
Our findings identify opportunities for collection discovery in DH, 
showcasing the importance of textual quality to image-oriented search 
and the effectiveness of the MLLM-based refinement pipeline. 
We release our code and the refined dataset at: \url{https://github.com/StevenXuf/RefinedGLAM4CIR}.
\end{abstract}

\section{Introduction}
\label{sec:intro}

Finding cultural heritage sources is essential to Digital Humanities (DH) research, 
as the objects surfaced by a search system shape the comparisons and interpretations. 
Galleries, libraries, archives, and museums (GLAM) preserve collections in which researchers may wish to compare materials or examine object variations. 
When the appropriate keywords (e.g., catalog terminology) are uncertain, a known object can provide a useful starting point as context. 
Composed Image Retrieval (CIR) makes this form of exploration possible by combining a reference image with a textual modifier 
that expresses the desired change to retrieve target images~\cite{vo2019composing}.

Multimodal retrieval has increasingly facilitated connections between visual and textual historical sources~\cite{xu2026aligning}.
However, its adoption in the GLAM domain remains limited.
EUFCC-CIR is the only dataset for that purpose~\cite{net2024eufcc}.
It provides \textless{}reference, modifier, target\textgreater{} triplets 
from metadata of the EUFCC-340K dataset~\cite{net2025eufcc340k}.
However, the textual modifiers in EUFCC-CIR come from a fixed template with hierarchical attribute labels,
which does not guarantee visually meaningful transformations from the reference images to target images. 
Particularly, some modifiers lack visual context or refer to attributes that are not identifiable in the reference, 
while some of them describe changes that the annotated targets do not visibly satisfy, resulting in false positives. 
Previous work on MLLM-based query reformulation for cultural heritage CIR identified such problematic triplets~\cite{xu2026culturalheritage}, 
but focused on retrieval and metadata use rather than repairing the annotations. 
We address this limitation in this study.

Annotation ambiguity is common in widely used CIR benchmarks such as CIRCO~\cite{baldrati2023searle}, CIRR~\cite{cirr}, and FashionIQ~\cite{fiq}. 
EUFCC-CIR presents an additional problem, since textual modifiers are often inconsistent with its reference or target image~\cite{xu2026culturalheritage}. 
Such inconsistencies can obscure whether a retrieval failure arises from an ineffective model or a defective ground-truth. 
Improving the linguistic and visual coherence of these modifiers is therefore important for interpretation and reproducibility of GLAM-oriented CIR experiments.

We investigate whether a state-of-the-art (SOTA) Multimodal Large Language Model (MLLM) 
can produce informative modifiers by observing the reference image and a sample of its annotated target images. 
The MLLM compares the reference image with the target images and requests the smallest clear shared change. 
Because the generation stage sees annotated targets, improvements reflect both rewritten language and additional visual evidence. 

We further examine the quality of the refined modifiers by benchmarking retrieval performance in the presence of typing errors.
In real life, users may misspell a word, transpose characters, and insert or omit spaces, potentially altering search results.
Thus, to examine this systematically, we apply seven controlled character- and spacing-level corruptions to the refined modifiers. 
We evaluate the original and refined modifiers with and without simulated corruptions, 
using multiple retrieval models on both the in-distribution and out-of-distribution splits of EUFCC-CIR. 

In sum, our contributions are threefold:
\begin{itemize}
    \item A reproducible, target-aware MLLM-based pipeline for refining noisy textual modifiers, accompanied by the refined EUFCC-CIR to support CIR research on GLAM collections.
    \item A systematical evaluation of the refined modifiers across multiple retrieval models, demonstrating their effectiveness in improving retrieval performance.
    \item A sensitivity analysis of refined modifiers to simulated typing errors, revealing their impact on retrieval performance and the robustness to imperfect textual inputs.
\end{itemize}

\section{Related Work}
\label{sec:related_work}

\paragraph{Composed Image Retrieval.}
CIR combines a visual example with language expressing a desired modification. 
Supervised approaches learn to compose these inputs.
For example, TIRG~\cite{vo2019composing} uses gated and residual transformations, Combiner~\cite{baldrati2022combiner} learns fusion in CLIP's embedding space~\cite{radford2021learning}, and CompoDiff~\cite{gu2024compodiff} employs conditional latent diffusion. 
Other supervised methods reduce dependence on annotated CIR triplets. 
Pic2Word~\cite{saito2023pic2word} and SEARLE~\cite{baldrati2023searle} learn visual pseudo-word representations, whereas LinCIR~\cite{gu2024lincir} trains a projection using text alone. 
In addition, training-free methods gain popularity for their zero-shot performance in CIR.
CIReVL~\cite{cirevl} chains multiple models to generate captions for target image retrieval, 
while WeiMoCIR~\cite{weimocir} employs an MLLM to caption candidate target images.
Reason-before-Retrieve~\cite{tang2025reason} introduces a reasoning stage before retrieval. 
LDRE~\cite{ldre} weights multiple modification-conditioned captions to capture diverse semantics of reference images.
Similarly, ImageScope~\cite{imagescope} and PeFuse~\cite{xu2026trainingfree} 
share the same concept of using MLLM-generated descriptions to perform retrieval tasks,
which was explored in cultural heritage collections~\cite{xu2026culturalheritage}.
Likewise, we use the pretrained retrieval models on MLLM-refined textual inputs.

\paragraph{Cultural heritage benchmarks for CIR.}
Cultural heritage discovery extends beyond matching known catalog terms. 
Whitelaw~\cite{whitelaw2015generous} advocates exploratory interfaces that reveal collection contents before users must formulate precise queries, while Lang and Ommer~\cite{lang2018attesting} demonstrate how visual similarity search can assist iconographic comparison in art history. 
To bridge the modality gap, Smits and Wevers~\cite{smits2023multimodal} examine its potential for exploring and enriching historical image collections, while Xu et al.~\cite{xu2026aligning} align historical posters and newspaper articles. 
These approaches motivate image-anchored discovery, but visual similarity cannot specify which aspects of a reference object should change.

A few cultural heritage datasets have been released. 
For example, VietFashion~\cite{vietfashion} has been curated for cultural outfits
and Thangka~\cite{thangka} for sketch-based Thangka image retrieval.
EUFCC-340K~\cite{net2025eufcc340k} organizes GLAM collection descriptions into hierarchical categories, covering broader aspects. 
On top of the EUFCC-340K dataset, EUFCC-CIR~\cite{net2024eufcc} constructs triplets from these metadata relationships. 
However, attribute substitutions do not necessarily correspond to a coherent visual change between two images.
This raises concerns about semantic compatibility among references, modifiers, and targets.
We therefore preserve EUFCC-CIR's annotated target sets while investigating modifier refinement without redefining ground truths.

\paragraph{Query expressiveness and robustness.}
A more informative instruction does not necessarily yield stable retrieval under imperfect text input. 
On historical photographs, Maksimova et al.~\cite{maksimova2024viability} report mixed effects from elaborating prompts and difficulties with locally specific names and Estonian queries.
MLLMs make visually grounded rewriting possible, whereas research on textual robustness distinguishes performance on clean inputs from performance under corruption~\cite{chen2023robustness}. 
Motivated by these concerns, we evaluate seven controlled corruptions on the same generated modifiers. 
This design investigates the quality of the refined modifiers and measures robustness to synthetic errors.
Unlike target-blind CIR evaluation methods, our refinement procedure observes annotated targets and is consequently regarded as an annotation intervention.

\section{Method}
\label{sec:method}

\begin{figure}[!ht]
  \centering
  \includegraphics[width=\linewidth,keepaspectratio=true]{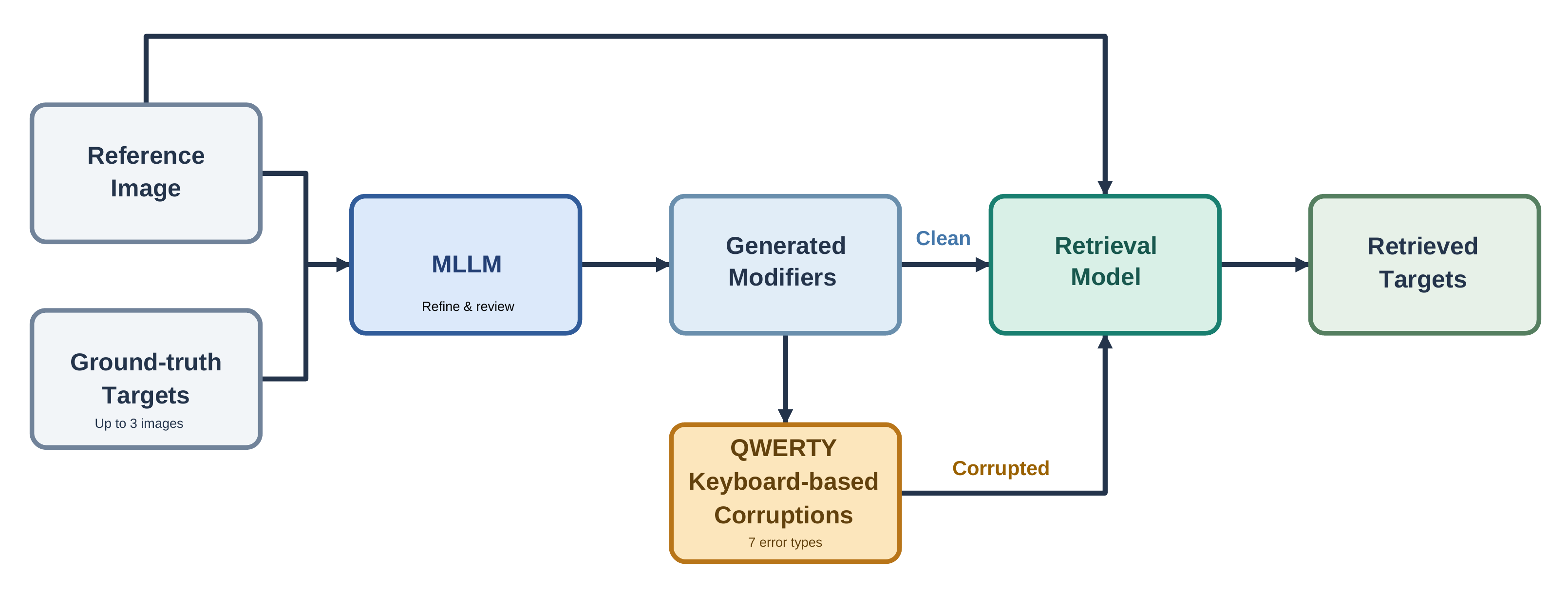}
  \caption{A SOTA MLLM generates a modifier from a reference image and up to three sampled targets (if more than one is available). 
  After that, QWERTY keyboard-based corruptions are applied to the generated modifiers.
  Retrieval models encode both generated clean and corrupted modifiers for searching target images ranked by cosine similarity.
  }
  \label{fig:method_overview}
\end{figure}

Our pipeline shown in \autoref{fig:method_overview} refines textual modifiers via an MLLM, constructs independent corruptions, and evaluates retrieval performance using pretrained retrieval models.

\paragraph{Task definition.}
CIR tasks aim to find the closest images that meet the requirements specified by modifiers conditioned on reference images.
For the $i$-th query $q_i(I_r^i,m_i)$ from query set \(\mathcal{Q}=\{q_i\}_{i=1}^{Q}\), let $I_r^i$ be the reference, $m_i$ the modifier, and $I_g^i$ the annotated ground-truth targets of size \(|I_g^i|\). 
The gallery $G=\{I_t^j\}_{j=1}^{N}$ contains candidate images in the corresponding split except the reference. 
The closest images are ranked by similarity scores using
\begin{equation}\label{eq:sorting}
    f(I_{r}^i,m_i,G)
    = \operatornamewithlimits{argsort}_{I_t^j\in\mathcal{G}} \, \operatorname{sim}(q(I_r^i,m_i),I_t^j),
\end{equation}
where \texttt{argsort} is the sorting operator by descending order
and \(\texttt{sim}(\cdot,\cdot)\) is the similarity score between the query and the current candidate image;
we use cosine similarity \cite{xu2026multimodalalignment}.
A retrieval model $\psi(\cdot)$ can encode
the reference, the modifier, and the ground-truth images, respectively.
As we focus on the refinement of modifiers instead of advanced fusion techniques, we use the $\ell_2$-normalized element-wise additive fusion for the composed query \(q_i\):
\begin{equation}\label{eq:fusion}
    \psi(q_i)=\operatorname{normalize}\left(\psi(I_r^i)+\psi(m_i)\right).
\end{equation}
Therefore the final score between the query and the candidate is:
\begin{equation}\label{eq:cosine}
    \mathrm{sim}(q_i,I_t^j)=\cos{(q_i,I_t^j)}=\frac{\psi(q_i)\psi(I_t^j)}{\lVert\psi(q_i)\rVert_2 \lVert\psi(I_t^j)\rVert_2}.
\end{equation}
Image-only and reference-only embeddings are also used  against those of candidate images for baselines. 

\paragraph{Target-aware modifier refinement.}
A single MLLM is used for both modifier generation and quality reviewing for inference efficiency.
For generation, the MLLM directly compares the reference with up to three ground-truth images due to a memory limit.
Prompts request the smallest clear shared visual change in an informal or daily English expression. 
A second difference is included only when essential, whereas incidental details and standalone target descriptions are discouraged. 
Generated modifiers should contain between 3 and 15 words.
For reviewing, language identification, length, and opening-action checks flag outliers for one image-grounded MLLM review, while ordinary outputs receive no further review.
The output is therefore a \emph{target-aware annotation} for modifier generation, rather than a target-blind search.
Generated modifiers are used for computing the score in \autoref{eq:fusion}, where the original modifier is replaced by the generated one:
\begin{equation}\label{eq:gen_modifier}
    m_i:=\operatornamewithlimits{MLLM}(I_r^i,I_g^1, \dots,I_g^Z), Z=\min(3,|I_g^i|).
\end{equation}

\paragraph{Controlled textual corruptions.}
To verify the robustness of the generated modifiers, we apply QWERTY keyboard-based corruptions independently via  
nlpaug~\cite{ma2019nlpaug}:
\begin{itemize}
    \item \emph{Character deletion}~\cite{karpukhin2019training}: remove a non-space character, e.g., \mbox{\texttt{"blue"} $\rightarrow$ \texttt{"bue"}}.
    \item \emph{Character insertion}~\cite{karpukhin2019training}: insert a letter or digit, e.g., \mbox{\texttt{"blue"} $\rightarrow$ \texttt{"blxue"}}.
    \item \emph{Character substitution}~\cite{moradi2021evaluating}: substitute a neighbouring QWERTY key, e.g., \mbox{\texttt{"blue"} $\rightarrow$ \texttt{"blie"}}.
    \item \emph{Adjacent-character transposition}~\cite{karpukhin2019training}: swap unequal adjacent letters or digits within a word, e.g., \mbox{\texttt{"blue"} $\rightarrow$ \texttt{"bule"}}.
    \item \emph{Character repetition}~\cite{moradi2021evaluating}: repeat a letter or digit, e.g., \mbox{\texttt{"blue"} $\rightarrow$ \texttt{"bllue"}}.
    \item \emph{Space insertion}~\cite{nather2020indepth}: split a word, e.g., \mbox{\texttt{"blue"} $\rightarrow$ \texttt{"bl ue"}}.
    \item \emph{Space deletion}~\cite{soni2019correcting}: join words, e.g., \mbox{\texttt{"blue vase"} $\rightarrow$ \texttt{"bluevase"}}.
\end{itemize}

Motivated by previous studies of typing behavior \cite{typingobservations,typingrate}, we adopt a categorical distribution over corruption severity levels, with the corresponding proportions and edit fractions specified in \autoref{tab:correspondence}.
This distribution reflects the assumption that mild typing errors are more common than severe ones.
Specifically, 75\% of queries undergo mild corruption, affecting 1--4\% of eligible character positions; 
20\% undergo moderate corruption, affecting 4--10\%; 
4\% undergo severe corruption, affecting 10--30\%; 
and the remaining 1\% undergo extreme corruption, affecting 30--100\%.
For each query, the edit budget is computed using the ceiling operation $\lceil fN \rceil$, 
where $f$ denotes the sampled edit fraction and $N$ is the number of eligible positions, ensuring at least one edit when eligible positions exist.
Word boundaries are considered eligible positions, while swap operations are restricted to disjoint character pairs.
Similar to \autoref{eq:gen_modifier}, each corrupted modifier is combined with the reference image in \autoref{eq:fusion}.
Importantly, these distributions are heuristic assumptions designed for controlled synthetic stress testing rather than empirically measured frequencies of human typing errors.

\begin{table}[!ht]
    \centering
    \begin{tabular}{lll}
    \toprule
          \textbf{Severity} & \textbf{Proportion} & \textbf{Edit fraction}  \\
    \midrule
         \textbf{Mild} & 0.75 & 1\% - 4\% \\
         \textbf{Moderate} & 0.20 & 4\% - 10\% \\
         \textbf{Severe} & 0.04 & 10\% - 30\% \\
         \textbf{Extreme} & 0.01 & 30\% - 100\% \\
    \bottomrule
    \end{tabular}
    \caption{The correspondence among severity, proportion, and edit fraction.}
    \label{tab:correspondence}
\end{table}

\paragraph{Evaluation metrics.}
Following the protocols for retrieval tasks, we use Recall, Mean Average Precision (mAP), and Mean Reciprocal Rank (MRR) for performance measurement.
Specifically, Recall measures the fraction of retrieved relevant items, mAP evaluates how well relevant items are ranked near the top of a list, and MRR measures the rank of the first relevant item.
Concretely, let $y_i(r)$ indicate binary relevance (0 or 1) at rank $r$ for query \(i\), $P_i(r)=\sum_{j=1}^{r}y_i(j)/r$ the sum of inverse of rank for all the relevant items in \(r\) items, and $h_i(K)=\sum_{r=1}^{K}y_i(r)$ the number of retrieved relevant targets in \(K\) items. For $Q$ queries,
\begin{equation}
 \mathrm{Recall}@K=\frac{1}{Q}\sum\limits_{i=1}^{Q}\frac{h_i(K)}{|I_g^i|},
\end{equation}
while
\begin{equation}
 \mathrm{mAP}@K=\frac{1}{Q}\sum\limits_{i=1}^{Q} A_i(K),
\end{equation}
where
\begin{equation}
 A_i(K)=\begin{cases}
 \displaystyle\frac{\sum_{r=1}^{K}P_i(r)y_i(r)}{h_i(K)},&h_i(K)>0,\\
 0,&h_i(K)=0.
 \end{cases}
\end{equation}
In addition, MRR is defined as:
\begin{equation}
    \mathrm{MRR}@K=\frac{1}{Q}\sum\limits_{i=1}^{Q}P_i(r_{\mathrm{1st}}),
\end{equation}
where \(r_{\mathrm{1st}}\) is the rank of the first relevant item within \(K\) items, and \(\mathrm{MRR}@K=0\) if no relevant items are retrieved.
To rule out randomness, we report the means and sample standard deviations (with Bessel's correction) 
for the averaged metrics at 4 cutoffs $K\in\{1,5,10,50\}$ across 3 runs.
\section{Experiments}
\label{sec:experiments}

We first introduce the noisy EUFCC-CIR dataset, then the evaluated models, 
and finally report the experimental results using MLLM-generated clean modifiers and those of corrupted modifiers.

\subsection{Dataset}

\begin{figure}[!htbp]
    \centering
    \begin{subfigure}[t]{0.48\textwidth}
        \centering
        \includegraphics[width=\linewidth,keepaspectratio=true]{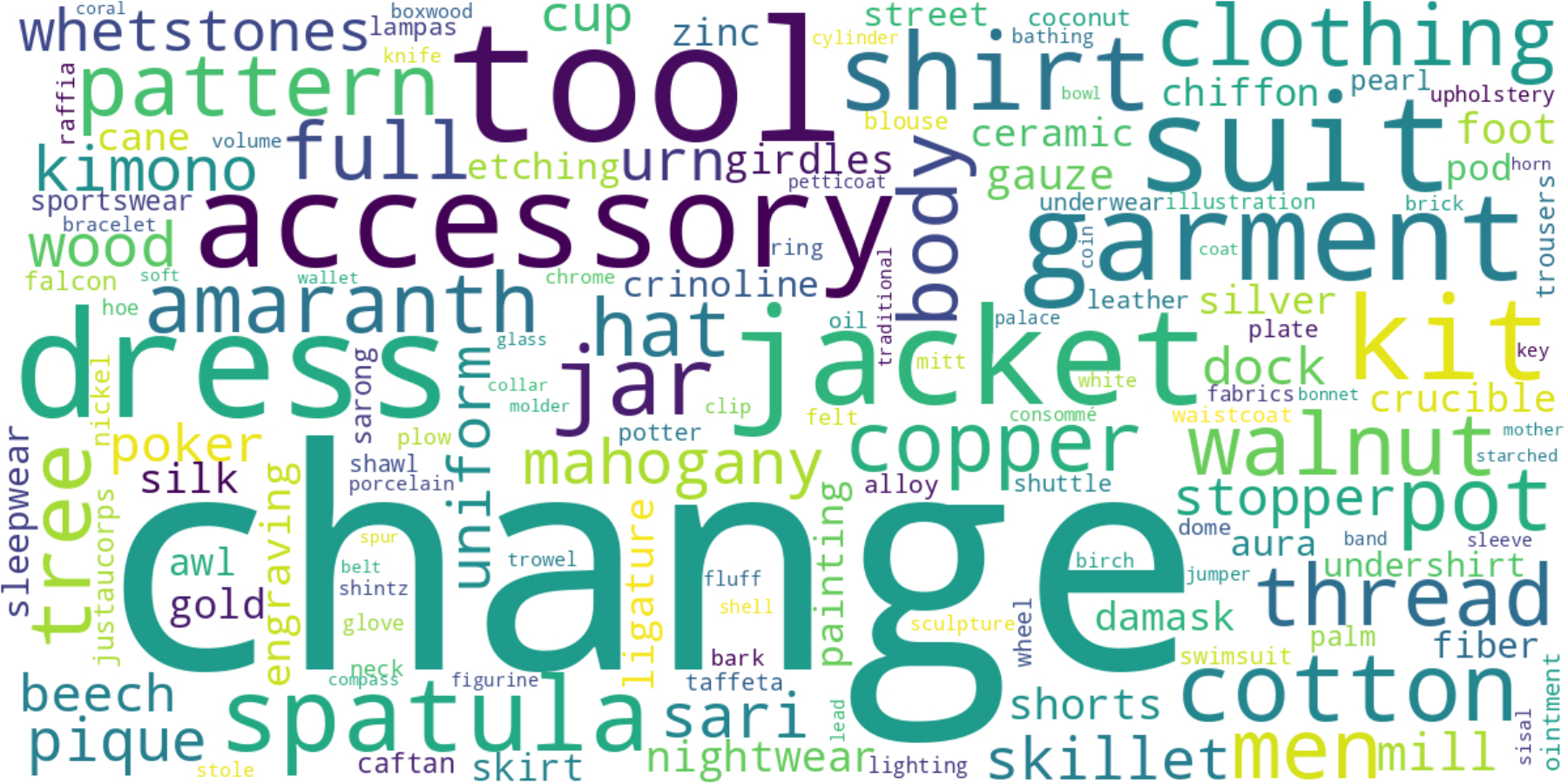}
        \caption{\texttt{test\_id} split.}
        \label{fig:cloud_id}
    \end{subfigure}
    \hfill
    \begin{subfigure}[t]{0.48\textwidth}
        \centering
        \includegraphics[width=\linewidth,keepaspectratio=true]{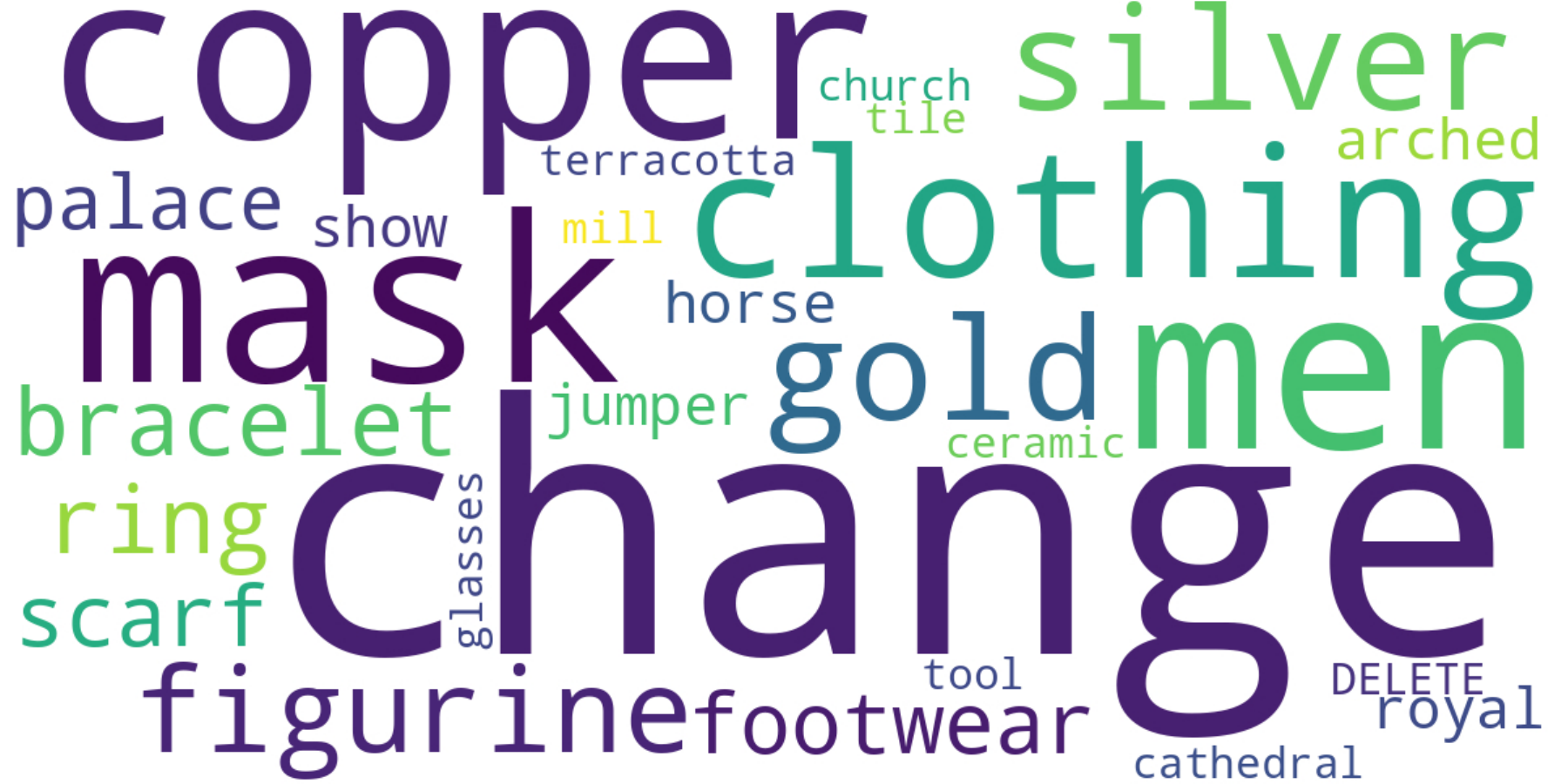}
        \caption{\texttt{test\_ood} split.}
        \label{fig:cloud_ood}
    \end{subfigure}
    \caption{Word clouds of original modifiers from the EUFCC-CIR dataset.}
    \label{fig:original_cloud}
\end{figure}

We refine the EUFCC-CIR~\cite{net2024eufcc} derived from the EUFCC-340K dataset \cite{net2025eufcc340k}. 
EUFCC-340K has 340K images that are structured by hierarchical attribute labels, from the high-level coarse labels to the low-level fine-grained ones.
EUFCC-CIR triplets are constructed using the images from the EUFCC-340K dataset that share coarse attribute labels but have different fine-grained attributes, and those fine-grained attributes are used in a fixed template.
The template (typically, \texttt{"change [attribute A] for [attribute B]"}) can be non-expressive and uninformative or visually inconsistent with the reference and targets. 
This is because high-level attribute labels also group visually heterogeneous objects, while low-level labels such as materials may encode distinct images, leading to a mismatch between modifiers and reference images or ground-truth targets.
These limitations motivate visually grounded refinement of EUFCC-CIR modifiers. 
We follow the data pre-processing protocol from \cite{xu2026culturalheritage}, and report the split sizes in \autoref{tab:split_size} after removing missing images and deduplicating.
As the training and validation splits from EUFCC-CIR are not available from the official repository,\footnote{\url{https://github.com/cesc47/eufcc-cir}}
we only apply our refinement pipeline on in-distribution (\texttt{test\_id}) and out-of-distribution (\texttt{test\_ood}) splits, and conduct robustness evaluation against corruptions on the generated modifiers on both splits.
We plot the word cloud of keywords of the original modifiers for \texttt{test\_id} in \autoref{fig:cloud_id} and that of \texttt{test\_ood} in \autoref{fig:cloud_ood}, respectively.

\begin{table}[!ht]
    \centering
    \begin{tabular}{lrr}
    \toprule
         & \texttt{test\_id} & \texttt{test\_ood} \\
    \midrule
         \textbf{\# Queries}& 1,429 & 81 \\
         \textbf{\# Gallery images}&  2,363 & 22,373 \\
    \bottomrule
    \end{tabular}
    \caption{Valid split sizes.}
    \label{tab:split_size}
\end{table}

\subsection{Models}

To generate modifiers, Qwen3-VL-8B-Instruct~\cite{bai2025qwen3vl}, a SOTA open-source MLLM, offers multi-image instruction following at scale.
We use the same model for modifier generation and outlier review to ensure the quality of modifiers. 
The prompts used for generation can be found in our repository.
We set \texttt{max\_new\_tokens} to 128 for deterministic text generation with greedy search.
To perform retrieval tasks, multiple pretrained retrieval models with ViT-B-32 backbones are used, including CLIP~\cite{clip}, OpenCLIP~\cite{cherti2023reproducible}, and SigLIP2~\cite{siglip2}.
Both CLIP and OpenCLIP use the softmax-based contrastive loss, while SigLIP2 uses the Sigmoid-based contrastive loss.
All the experiments are implemented using \texttt{PyTorch} on a single NVIDIA A6000 GPU with 48\,GB of memory across three
seeds (42, 43, and 44).

\subsection{Retrieval Performance with Clean and Corrupted Generated Modifiers}

\begin{figure}[!ht]
    \centering
    \begin{subfigure}[t]{0.48\textwidth}
        \centering
        \includegraphics[width=\linewidth,keepaspectratio=true]{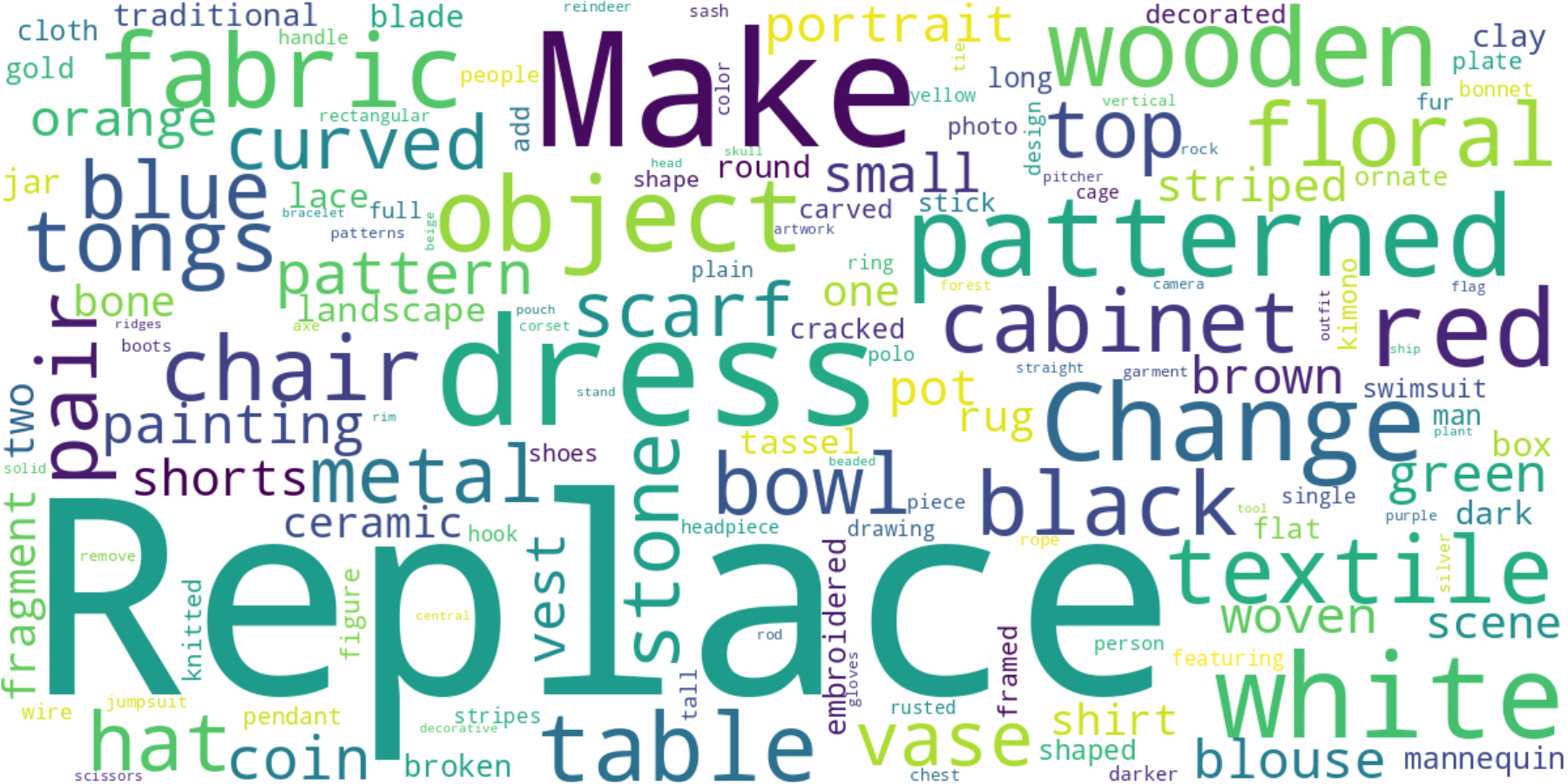}
        \caption{\texttt{test\_id} split.}
        \label{fig:cloud_id_gen_42}
    \end{subfigure}
    \hfill
    \begin{subfigure}[t]{0.48\textwidth}
        \centering
        \includegraphics[width=\linewidth,keepaspectratio=true]{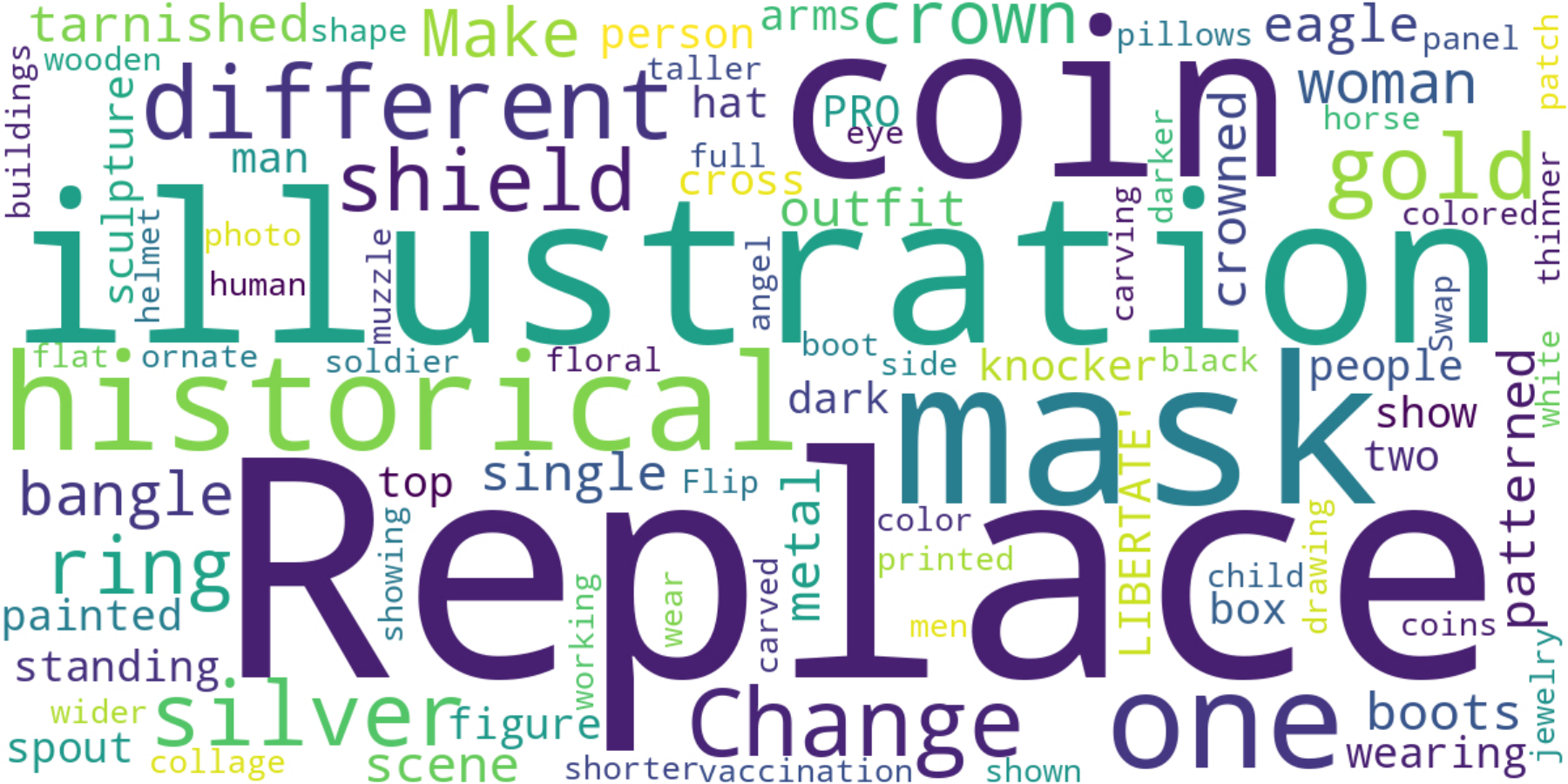}
        \caption{\texttt{test\_ood} split.}
        \label{fig:cloud_ood_gen_42}
    \end{subfigure}
    \caption{Word clouds of generated modifiers with Qwen3-VL-8B model (with seed 42) using original reference images and up to three corresponding target images.}
    \label{fig:generated_cloud_42}
\end{figure}

We show the word clouds of the Qwen-generated modifiers on both splits under the fixed seed 42 in \autoref{fig:generated_cloud_42}. 
Word clouds using other seeds can be found in \autoref{app:word_cloud_ext}.
Comparing with word clouds in \autoref{fig:original_cloud}, we observe more diverse words in \autoref{fig:generated_cloud_42}.
\autoref{tab:length} and \autoref{tab:unique} report the statistics of modifier length and number of unique words for both splits, respectively.
Both tables further confirm the expressiveness and diversity of the generated modifiers.

\begin{table}[!ht]
    \centering
    \begin{tabular}{lll}
    \toprule
         & \texttt{test\_id} &\texttt{test\_ood}  \\
    \midrule
         \textbf{Original} & 4.33 & 4.42 \\
         \textbf{Generated} & 7.76\textsubscript{$\pm$0.01} & 7.78\textsubscript{$\pm$0.07} \\
    \bottomrule
    \end{tabular}
    \caption{Mean lengths of modifiers with standard deviations across \textit{three} seeds on both splits. Length counts the number of whitespace-separated words in each modifier.}
    \label{tab:length}
\end{table}

\begin{table}[!ht]
    \centering
    \begin{tabular}{lll}
    \toprule
         & \texttt{test\_id} &\texttt{test\_ood}  \\
    \midrule
         \textbf{Original} & 350 & 28 \\
         \textbf{Generated} & 814.33\textsubscript{$\pm$2.52} & 105.33\textsubscript{$\pm$6.66} \\
    \bottomrule
    \end{tabular}
    \caption{Count of unique words (mean \(\pm\) std) in modifiers across \textit{three} seeds on both splits.}
    \label{tab:unique}
\end{table}

After generating the modifiers, we simulate the daily typing errors to investigate the impact on refined modifiers.
\autoref{tab:siglip2_perf} summarizes evaluation results using SigLIP2. 
Results of CLIP and OpenCLIP can be found in \autoref{app:ext_perf}.
For comparison, we add deterministic baselines using only original modifiers, only the reference image, and both the reference image plus the original modifiers to retrieve target images.
Similarly, the generated modifier only, and the reference plus the generated modifier are used to retrieve targets.
Additionally, corruption rows include the reference image with the respective corruption as the query.
From \autoref{tab:siglip2_perf}, we observe using generated modifiers alone achieves the best performance for all metrics, indicating that generated modifiers contain useful information from the targets.
When combining reference images with the generated modifiers, the performance drops on both splits. 
On \texttt{test\_id}, the performance of all metrics is still better than all baselines, while Recall and MRR fall behind baselines on \texttt{test\_ood}.
Adding corruptions reduces performance on \texttt{test\_id}, but it occasionally improves the performance on \texttt{test\_ood} split.
The improvement on \texttt{test\_ood} may result from textual corruptions inadvertently shifting query embeddings closer to target images. 
This effect is amplified by the smaller test set (81 vs. 1,429 queries), where each query contributes approximately 1.23\% to the overall performance. 

\begin{table}[!ht]
    \centering
    \setlength{\tabcolsep}{3pt}
    \begin{tabular}{@{}l*{6}{r}@{}}
        \toprule
        & \multicolumn{3}{c}{\texttt{test\_id}} & \multicolumn{3}{c}{\texttt{test\_ood}} \\
        \cmidrule(lr){2-4}\cmidrule(lr){5-7}
        Condition & Recall ($\uparrow$)  & MRR ($\uparrow$)  & mAP ($\uparrow$)  & Recall ($\uparrow$)  & MRR ($\uparrow$) & mAP ($\uparrow$) \\
        \midrule
        Reference only & 16.39 & 10.23 & 9.68 & 4.66 & 5.81 & 5.10 \\
        Original modifier & 12.26 & 5.31 & 5.08 & \underline{8.10} & 2.17 & 2.29 \\
        Reference + original & 18.03 & 10.40 & 9.96 & 5.72 & 7.21 & 6.06 \\
        \midrule
        Generated modifier & \textbf{45.68}\textsubscript{$\pm$\textbf{0.06}} & \textbf{31.75}\textsubscript{$\pm$\textbf{0.12}} & \textbf{30.66}\textsubscript{$\pm$\textbf{0.15}} & \textbf{8.85}\textsubscript{$\pm$\textbf{0.19}} & \textbf{9.52}\textsubscript{$\pm$\textbf{0.53}} & \textbf{8.53}\textsubscript{$\pm$\textbf{0.28}} \\
        Reference + generated & \underline{24.22\textsubscript{$\pm$0.04}} & \underline{13.95\textsubscript{$\pm$0.06}} & \underline{13.28\textsubscript{$\pm$0.07}} & 6.98\textsubscript{$\pm$0.19} & 7.04\textsubscript{$\pm$0.55} & 6.33\textsubscript{$\pm$0.45} \\
        \midrule
        Character deletion & 22.96\textsubscript{$\pm$0.13} & 13.34\textsubscript{$\pm$0.18} & 12.70\textsubscript{$\pm$0.14} & 6.60\textsubscript{$\pm$0.06} & 7.03\textsubscript{$\pm$0.55} & 6.22\textsubscript{$\pm$0.48} \\
        Character insertion & 23.00\textsubscript{$\pm$0.16} & 13.16\textsubscript{$\pm$0.10} & 12.53\textsubscript{$\pm$0.11} & 7.06\textsubscript{$\pm$0.40} & \underline{7.55\textsubscript{$\pm$0.27}} & \underline{6.61\textsubscript{$\pm$0.29}} \\
        Character substitution & 22.93\textsubscript{$\pm$0.21} & 13.18\textsubscript{$\pm$0.12} & 12.51\textsubscript{$\pm$0.08} & 6.69\textsubscript{$\pm$0.13} & 7.25\textsubscript{$\pm$0.49} & 6.34\textsubscript{$\pm$0.43} \\
        Transposition & 23.25\textsubscript{$\pm$0.12} & 13.20\textsubscript{$\pm$0.16} & 12.59\textsubscript{$\pm$0.14} & 7.18\textsubscript{$\pm$0.14} & 7.24\textsubscript{$\pm$0.26} & 6.31\textsubscript{$\pm$0.23} \\
        Character repetition & 23.45\textsubscript{$\pm$0.04} & 13.48\textsubscript{$\pm$0.18} & 12.85\textsubscript{$\pm$0.14} & 7.06\textsubscript{$\pm$0.48} & 7.34\textsubscript{$\pm$0.56} & 6.50\textsubscript{$\pm$0.65} \\
        Space insertion & 22.86\textsubscript{$\pm$0.30} & 13.26\textsubscript{$\pm$0.24} & 12.64\textsubscript{$\pm$0.23} & 6.61\textsubscript{$\pm$0.13} & 7.44\textsubscript{$\pm$0.19} & 6.40\textsubscript{$\pm$0.19} \\
        Space deletion & 23.91\textsubscript{$\pm$0.04} & 13.65\textsubscript{$\pm$0.08} & 12.98\textsubscript{$\pm$0.06} & 7.60\textsubscript{$\pm$0.48} & 6.73\textsubscript{$\pm$0.61} & 6.10\textsubscript{$\pm$0.47} \\
        \bottomrule
    \end{tabular}
    \caption{CIR performance (\%) across \textit{three} seeds using \textbf{SigLIP2} with ViT-B-32 (\texttt{google/siglip2-base-patch32-256}) with Qwen-generated modifiers. 
    Deterministic baselines show single values because no generation is involved.
    For other rows of each metric, means with standard deviations are reported across runs for the averaged performance at $K\in\{1,5,10,50\}$. 
    Modifier-only rows use text alone; reference-only uses the reference image; the reference+text uses both to retrieve targets.
    Corruption rows use the reference image plus the corrupted generated modifier to retrieve targets. 
    \textbf{Best} values are highlighted in \textbf{bold}, while \underline{second-best} values are \underline{underlined} column-wise.
    }
    \label{tab:siglip2_perf}
\end{table}

\begin{figure}[!htbp]
    \centering
    \includegraphics[width=\linewidth,keepaspectratio=true]{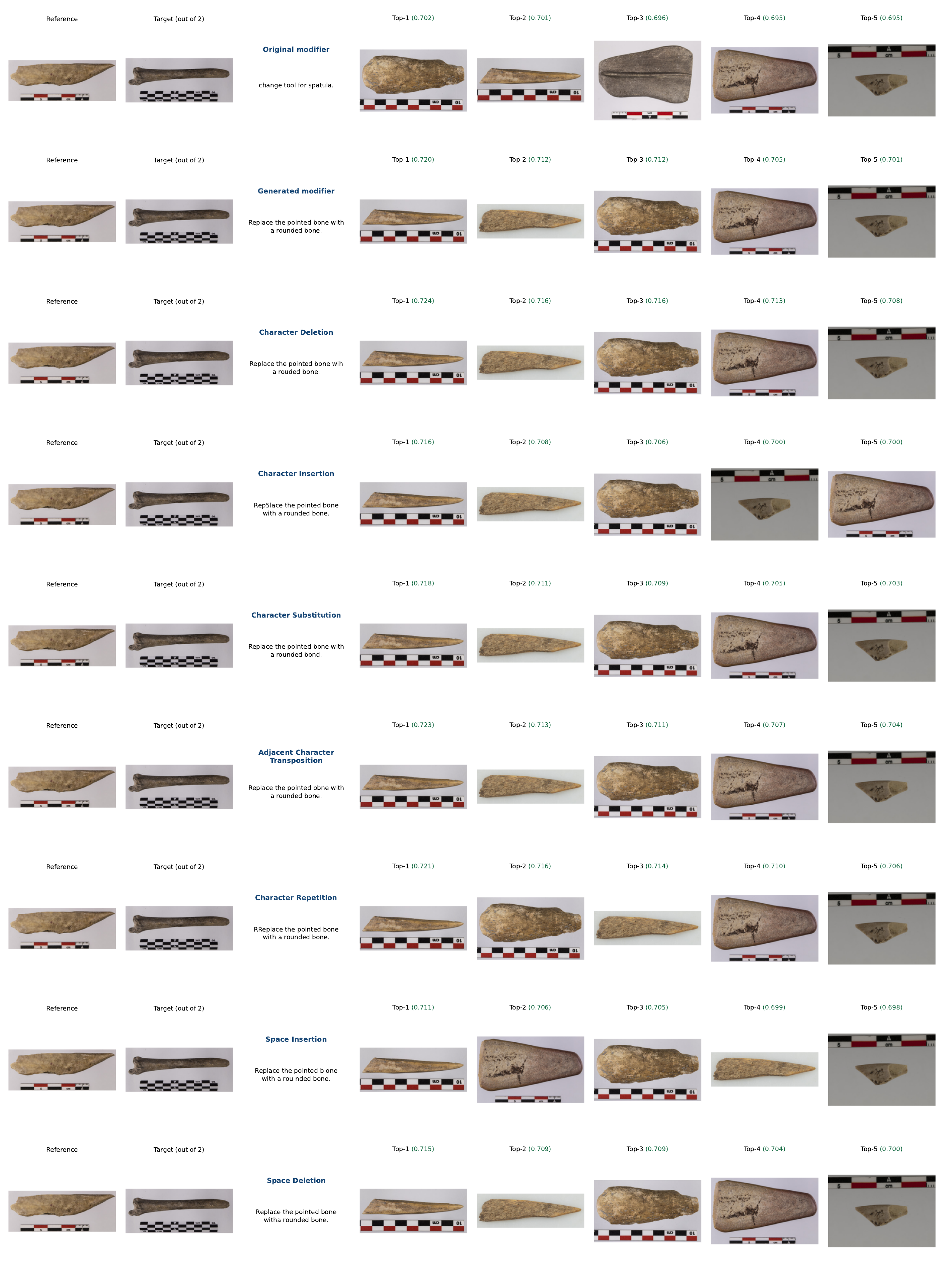}
    \caption{Top-five retrieved examples with \textbf{SigLIP2} using the reference image plus either Qwen-generated modifiers or their respective corruptions on the \texttt{test\_id} split. 
    Only 1 out of N target images is shown.
    Cosine similarity of the query with the candidate image is highlighted in \textcolor{ForestGreen}{green}.
    No ground-truth targets are retrieved.
    }
    \label{fig:example_test_id_siglip}
\end{figure}

\begin{figure}[!htbp]
    \centering
    \includegraphics[width=\linewidth,keepaspectratio=true]{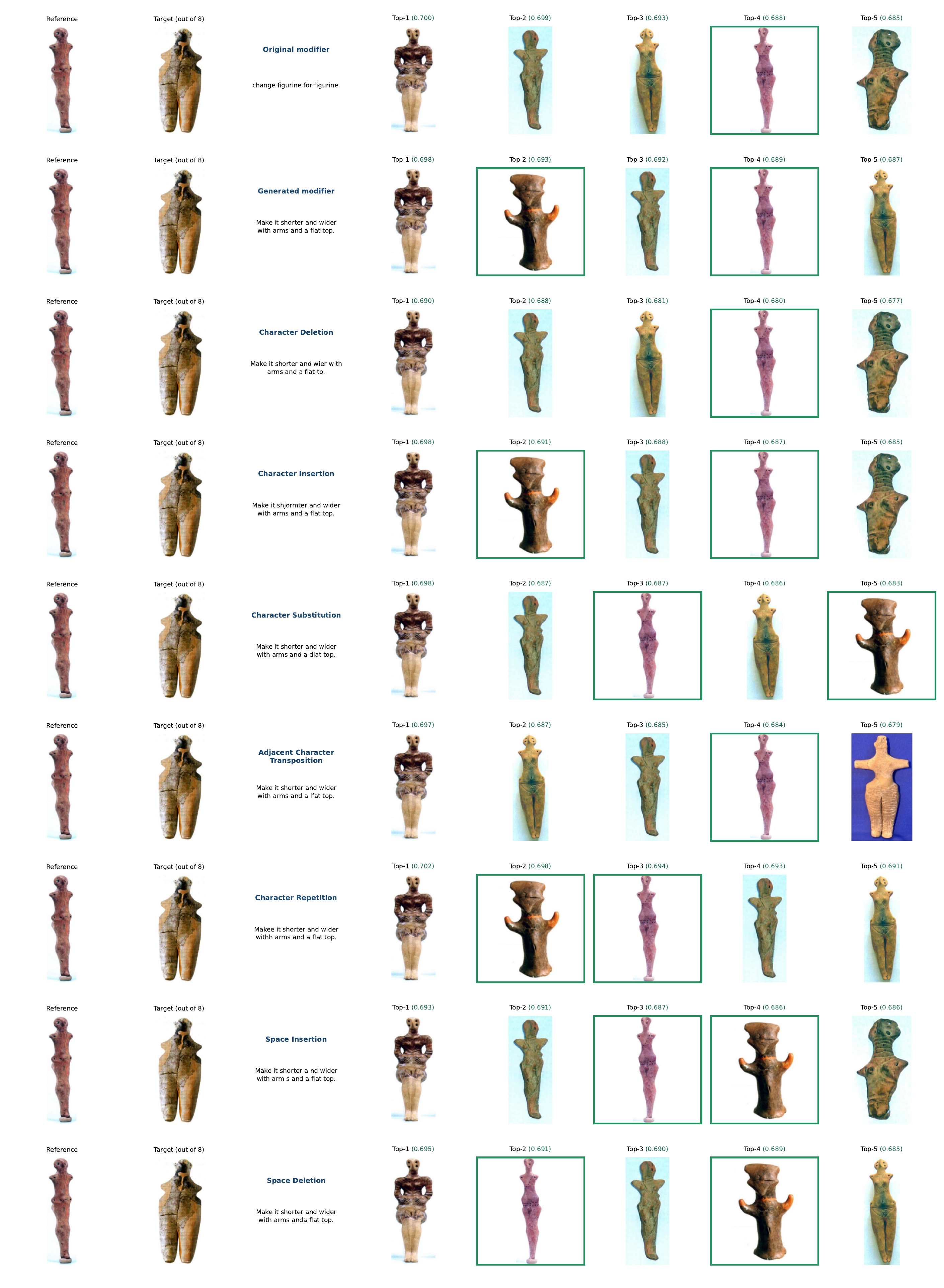}
    \caption{Top-five retrieved examples with \textbf{SigLIP2} using the reference image plus either Qwen-generated modifiers or their respective corruptions on the \texttt{test\_ood} split.
    Only 1 out of N target images is shown.
    Cosine similarity of the query with the candidate image is highlighted in \textcolor{ForestGreen}{green}.
    Correctly retrieved results are marked with \fcolorbox{ForestGreen}{white}{green boxes}.
    }
    \label{fig:example_test_ood_siglip}
\end{figure}

To provide qualitative insights into retrieval performance, we present representative retrieval examples using SigLIP2 with Qwen-generated modifiers and their corresponding corrupted variants. Specifically, \autoref{fig:example_test_id_siglip} illustrates a failure case on the \texttt{test\_id} split, whereas \autoref{fig:example_test_ood_siglip} demonstrates a successful case on the \texttt{test\_ood} split, where two ground-truth images are ranked among the top five retrieved results.
Retrieval examples of CLIP and OpenCLIP can be found in \autoref{app:sub_examples}. 

\section{Discussion}

The results connecting annotation quality with retrieval sensitivity should be interpreted with caution.
First, refined modifiers use annotated targets that researchers would not ordinarily possess when initiating a search. 
Retrieval differences therefore reflect additional visual evidence alongside clearer wording. 
Generation and correction also share the same MLLM's biases. 
Modifier faithfulness and compatibility require additional human assessment.

Corruptions can occasionally improve individual rankings despite reducing linguistic quality.
Such gains do not establish broadly improved instructions due to a small query size. 
The 81-query \texttt{test\_ood} split also has a much larger gallery than \texttt{test\_id}, and  
therefore performance differences cannot be attributed to distribution shift without controlling for gallery size and target image size.
Severity proportions are experimental assumptions; 
rounding also changes effective severity across text lengths and operators. 

Equal-weight additive fusion does not explicitly express the requested transformation. 
Cross-modal alignment~\cite{xu2026multimodalalignment} and fusion-weight ablations could distinguish representation limitations from annotation effects. 
Moreover, our findings concern one MLLM and three retrieval models. 
Therefore, future work should consider other models to test generalizability further.

Finally, our findings have important implications for DH. 
Visual similarity alone cannot establish cultural significance of heritage objects. 
GLAM search interfaces should therefore clearly identify machine-generated modifiers and allow users to inspect and revise them. 
Human evaluation across cultural backgrounds remains essential before drawing conclusions about improvements in historical reasoning.
\section{Conclusion}

We have benchmarked the performance of refined modifiers via target-conditioned MLLM generation.
Our approach delivers two- to three-fold improvements in retrieval performance.
We further showed that typing corruptions on generated modifiers generally slightly reduce retrieval performance,
although effects vary across metrics and retrieval models.
Our proposed pipeline can assist exploration of image-grounded interpretation with other noisy historical GLAM datasets 
and also support image comparison among cultural heritage collections.
\section*{Disclosure of AI Use}

Generative AI tools were used to assist in identifying relevant literature, improving the clarity and quality of academic writing, and supporting code development. All AI-assisted outputs were reviewed, verified, and refined by the authors, who take full responsibility for the final content.
\section*{Acknowledgments}

Research supported by the PRIDE program of the Luxembourg National Research Fund 
through the Doctoral Training Unit ``Deep Data Science of Digital History'' (PRIDE21/16758026/D4H).

\printbibliography

\appendix
\section{Supplementary Word Clouds}
\label{app:word_cloud_ext}

\begin{figure}[!ht]
    \centering
    \begin{subfigure}[t]{0.48\textwidth}
        \centering
        \includegraphics[width=\linewidth,keepaspectratio=true]{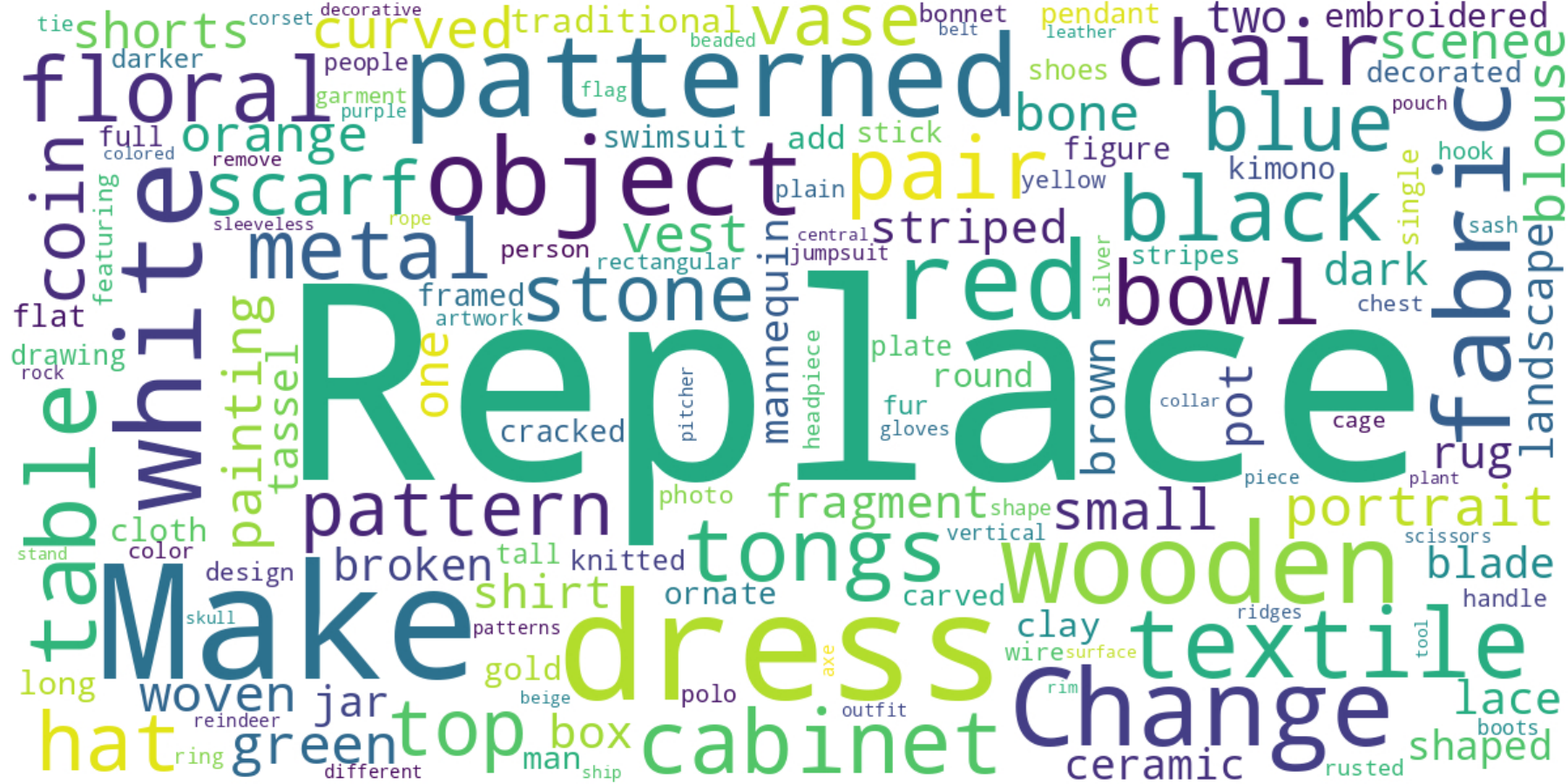}
        \caption{\texttt{test\_id} split.}
        \label{fig:cloud_id_gen_43}
    \end{subfigure}
    \hfill
    \begin{subfigure}[t]{0.48\textwidth}
        \centering
        \includegraphics[width=\linewidth,keepaspectratio=true]{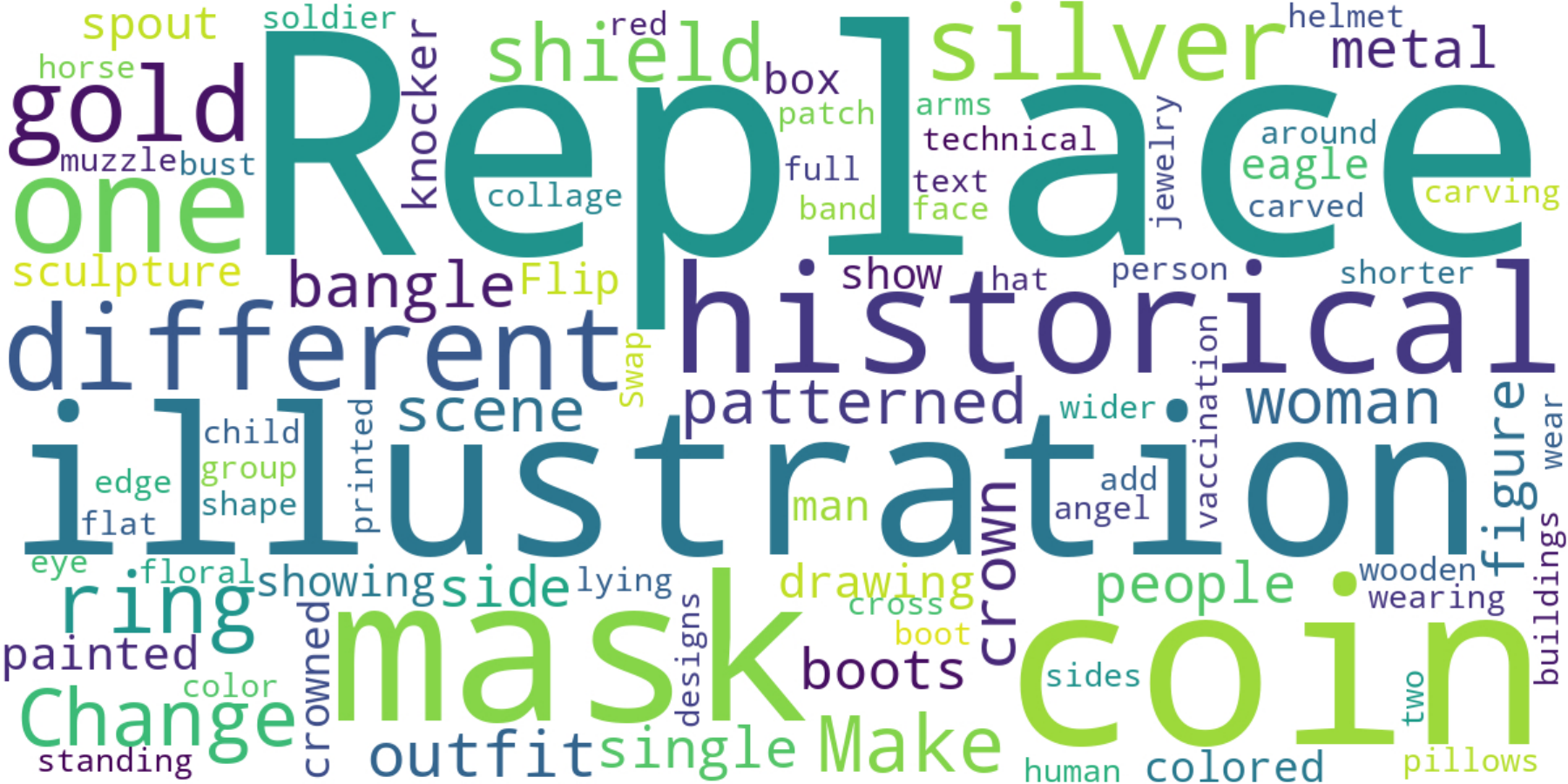}
        \caption{\texttt{test\_ood} split.}
        \label{fig:cloud_ood_gen_43}
    \end{subfigure}
    \caption{Word clouds of Qwen-generated modifiers for seed 43.}
    \label{fig:generated_cloud_43}
\end{figure}

\begin{figure}[!ht]
    \centering
    \begin{subfigure}[t]{0.48\textwidth}
        \centering
        \includegraphics[width=\linewidth,keepaspectratio=true]{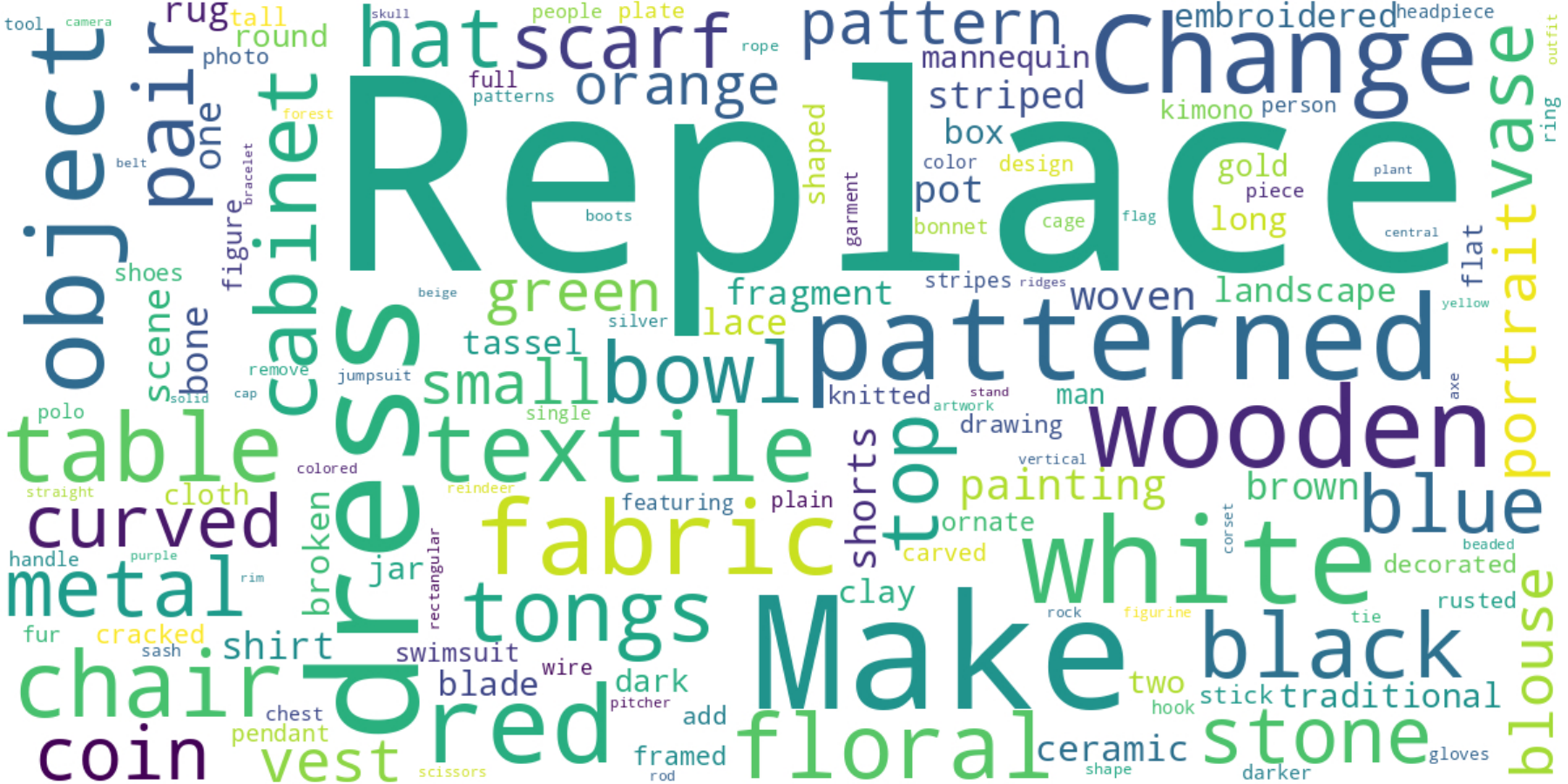}
        \caption{\texttt{test\_id} split.}
        \label{fig:cloud_id_gen_44}
    \end{subfigure}
    \hfill
    \begin{subfigure}[t]{0.48\textwidth}
        \centering
        \includegraphics[width=\linewidth,keepaspectratio=true]{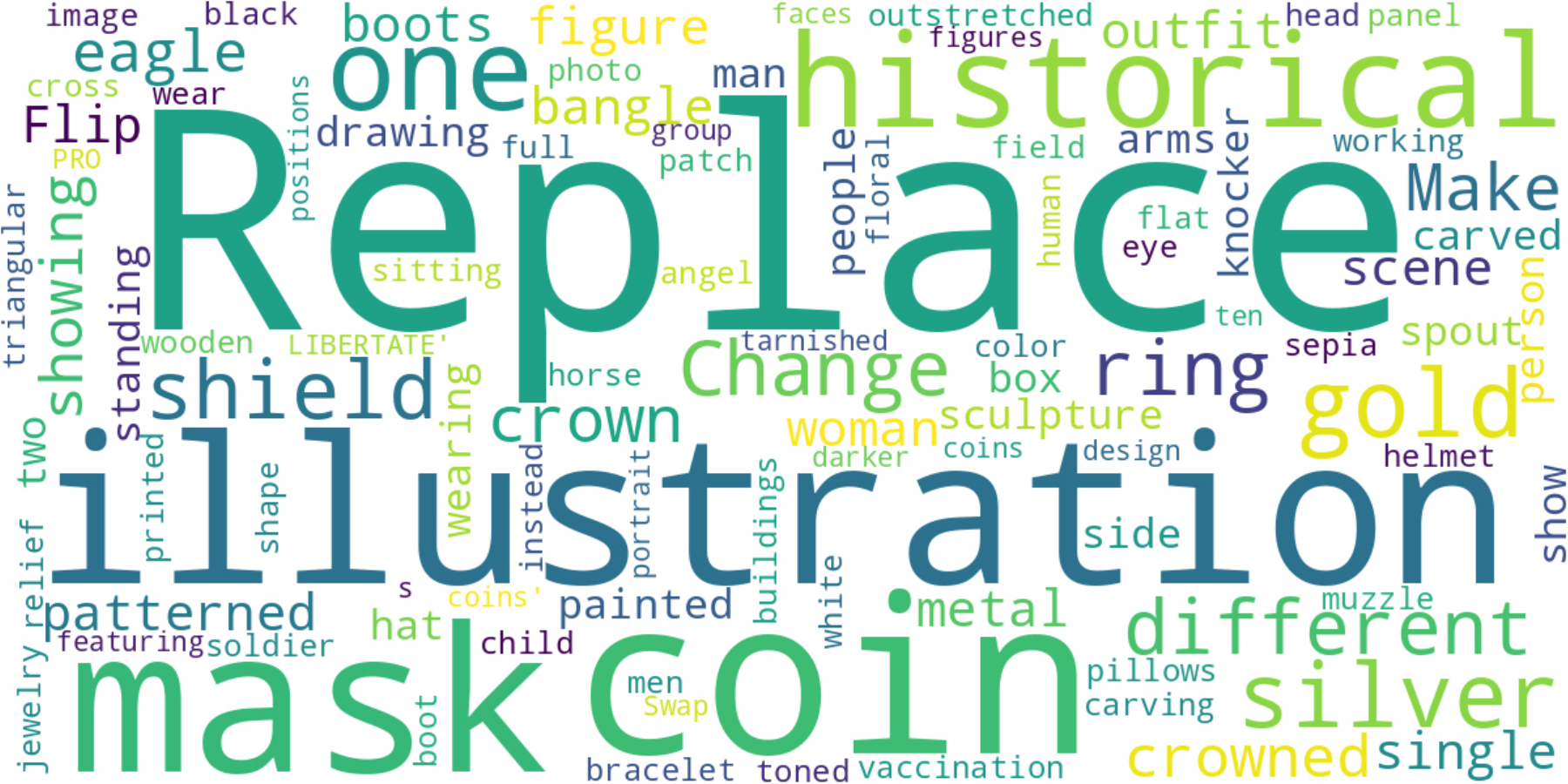}
        \caption{\texttt{test\_ood} split.}
        \label{fig:cloud_ood_gen_44}
    \end{subfigure}
    \caption{Word clouds of Qwen-generated modifiers for seed 44.}
    \label{fig:generated_cloud_44}
\end{figure}

\autoref{fig:generated_cloud_43} and \autoref{fig:generated_cloud_44} show the word clouds of generated modifiers for seeds 43 and 44, respectively.

\section{Retrieval Performance of CLIP and OpenCLIP}
\label{app:ext_perf}

We show the retrieval performance across three seeds using CLIP and OpenCLIP models with the same Qwen-generated modifiers along with the same corruptions in \autoref{tab:clip_perf} and \autoref{tab:openclip_perf}, respectively.
Both of them underperform SigLIP2.

\begin{table}[!ht]
    \centering
    \setlength{\tabcolsep}{3pt}
    \begin{tabular}{@{}l*{6}{r}@{}}
        \toprule
        & \multicolumn{3}{c}{\texttt{test\_id}} & \multicolumn{3}{c}{\texttt{test\_ood}} \\
        \cmidrule(lr){2-4}\cmidrule(lr){5-7}
        Condition & Recall ($\uparrow$)  & MRR ($\uparrow$)  & mAP ($\uparrow$)  & Recall ($\uparrow$)  & MRR ($\uparrow$) & mAP ($\uparrow$) \\
        \midrule
        Reference only & 14.15 & 8.00 & 7.55 & 5.13 & 5.89 & 5.29 \\
        Original modifier & 9.58 & 4.35 & 4.14 & 4.59 & 5.24 & 4.68 \\
        Reference + original & 15.45 & 9.23 & 8.66 & 6.91 & 6.69 & 6.22 \\
        \midrule
        Generated modifier & \textbf{31.46}\textsubscript{$\pm$\textbf{0.08}} & \textbf{18.53}\textsubscript{$\pm$\textbf{0.22}} & \textbf{18.05}\textsubscript{$\pm$\textbf{0.18}} & 6.21\textsubscript{$\pm$0.25} & 4.50\textsubscript{$\pm$1.27} & 4.05\textsubscript{$\pm$0.97} \\
        Reference + generated & \underline{20.11\textsubscript{$\pm$0.07}} & 11.17\textsubscript{$\pm$0.11} & 10.70\textsubscript{$\pm$0.11} & \underline{6.92\textsubscript{$\pm$0.06}} & 7.05\textsubscript{$\pm$0.47} & 6.37\textsubscript{$\pm$0.41} \\
        \midrule
        Character deletion & 19.20\textsubscript{$\pm$0.06} & 10.61\textsubscript{$\pm$0.24} & 10.08\textsubscript{$\pm$0.19} & 6.20\textsubscript{$\pm$0.51} & 7.16\textsubscript{$\pm$0.58} & 6.54\textsubscript{$\pm$0.50} \\
        Character insertion & 19.05\textsubscript{$\pm$0.00} & 10.53\textsubscript{$\pm$0.14} & 10.05\textsubscript{$\pm$0.10} & 6.58\textsubscript{$\pm$0.46} & \textbf{7.60}\textsubscript{$\pm$\textbf{0.95}} & \textbf{6.92}\textsubscript{$\pm$\textbf{0.91}} \\
        Character substitution & 19.15\textsubscript{$\pm$0.13} & 10.81\textsubscript{$\pm$0.22} & 10.28\textsubscript{$\pm$0.19} & 6.46\textsubscript{$\pm$0.27} & 7.24\textsubscript{$\pm$0.28} & 6.50\textsubscript{$\pm$0.23} \\
        Transposition & 19.41\textsubscript{$\pm$0.16} & 10.98\textsubscript{$\pm$0.12} & 10.46\textsubscript{$\pm$0.07} & 6.63\textsubscript{$\pm$0.40} & 7.12\textsubscript{$\pm$0.38} & 6.37\textsubscript{$\pm$0.24} \\
        Character repetition & 19.25\textsubscript{$\pm$0.18} & 10.78\textsubscript{$\pm$0.33} & 10.24\textsubscript{$\pm$0.36} & 6.90\textsubscript{$\pm$0.20} & \underline{7.34\textsubscript{$\pm$0.54}} & \underline{6.72\textsubscript{$\pm$0.49}} \\
        Space insertion & 19.14\textsubscript{$\pm$0.19} & 10.70\textsubscript{$\pm$0.05} & 10.16\textsubscript{$\pm$0.07} & 6.51\textsubscript{$\pm$0.02} & 7.22\textsubscript{$\pm$0.67} & 6.64\textsubscript{$\pm$0.53} \\
        Space deletion & 20.05\textsubscript{$\pm$0.02} & \underline{11.44\textsubscript{$\pm$0.08}} & \underline{10.93\textsubscript{$\pm$0.08}} & \textbf{7.15}\textsubscript{$\pm$\textbf{0.36}} & 7.13\textsubscript{$\pm$0.84} & 6.40\textsubscript{$\pm$0.79} \\
        \bottomrule
    \end{tabular}
    \caption{CIR performance (\%) across \textit{three} seeds using \textbf{CLIP} with ViT-B-32 (\texttt{openai/clip-vit-base-patch32}) with the same Qwen-generated modifiers. 
    }
    \label{tab:clip_perf}
\end{table}

\begin{table}[!ht]
    \centering
    \setlength{\tabcolsep}{3pt}
    \begin{tabular}{@{}l*{6}{r}@{}}
        \toprule
        & \multicolumn{3}{c}{\texttt{test\_id}} & \multicolumn{3}{c}{\texttt{test\_ood}} \\
        \cmidrule(lr){2-4}\cmidrule(lr){5-7}
        Condition & Recall ($\uparrow$)  & MRR ($\uparrow$)  & mAP ($\uparrow$)  & Recall ($\uparrow$)  & MRR ($\uparrow$) & mAP ($\uparrow$) \\
        \midrule
        Reference only & 15.24 & 8.71 & 8.30 & 4.23 & 5.67 & 5.26 \\
        Original modifier & 9.34 & 4.15 & 3.92 & 2.22 & 1.66 & 1.50 \\
        Reference + original & 16.55 & 9.22 & 8.79 & 5.75 & \underline{6.40} & \underline{5.92} \\
        \midrule
        Generated modifier & \textbf{41.62}\textsubscript{$\pm$\textbf{0.08}} & \textbf{28.22}\textsubscript{$\pm$\textbf{0.30}} & \textbf{27.45}\textsubscript{$\pm$\textbf{0.26}} & \textbf{8.28}\textsubscript{$\pm$\textbf{0.30}} & \textbf{8.36}\textsubscript{$\pm$\textbf{1.42}} & \textbf{8.13}\textsubscript{$\pm$\textbf{1.17}} \\
        Reference + generated & \underline{23.32\textsubscript{$\pm$0.07}} & \underline{12.86\textsubscript{$\pm$0.14}} & \underline{12.34\textsubscript{$\pm$0.12}} & 5.96\textsubscript{$\pm$0.08} & 5.57\textsubscript{$\pm$0.39} & 5.33\textsubscript{$\pm$0.37} \\
        \midrule
        Character deletion & 21.69\textsubscript{$\pm$0.19} & 12.12\textsubscript{$\pm$0.23} & 11.59\textsubscript{$\pm$0.21} & 5.41\textsubscript{$\pm$0.36} & 5.48\textsubscript{$\pm$0.65} & 5.18\textsubscript{$\pm$0.42} \\
        Character insertion & 21.45\textsubscript{$\pm$0.23} & 11.79\textsubscript{$\pm$0.15} & 11.25\textsubscript{$\pm$0.12} & 5.63\textsubscript{$\pm$0.24} & 5.11\textsubscript{$\pm$0.29} & 4.93\textsubscript{$\pm$0.29} \\
        Character substitution & 21.30\textsubscript{$\pm$0.23} & 11.78\textsubscript{$\pm$0.31} & 11.28\textsubscript{$\pm$0.31} & 5.41\textsubscript{$\pm$0.31} & 6.06\textsubscript{$\pm$0.86} & 5.72\textsubscript{$\pm$0.76} \\
        Transposition & 21.99\textsubscript{$\pm$0.12} & 12.37\textsubscript{$\pm$0.16} & 11.83\textsubscript{$\pm$0.14} & 5.75\textsubscript{$\pm$0.33} & 5.47\textsubscript{$\pm$0.56} & 5.20\textsubscript{$\pm$0.52} \\
        Character repetition & 21.68\textsubscript{$\pm$0.14} & 11.97\textsubscript{$\pm$0.12} & 11.48\textsubscript{$\pm$0.13} & 5.63\textsubscript{$\pm$0.13} & 5.21\textsubscript{$\pm$0.41} & 4.94\textsubscript{$\pm$0.35} \\
        Space insertion & 21.55\textsubscript{$\pm$0.22} & 11.89\textsubscript{$\pm$0.13} & 11.31\textsubscript{$\pm$0.11} & 5.81\textsubscript{$\pm$0.32} & 5.89\textsubscript{$\pm$0.39} & 5.53\textsubscript{$\pm$0.35} \\
        Space deletion & 22.65\textsubscript{$\pm$0.19} & 12.53\textsubscript{$\pm$0.28} & 12.01\textsubscript{$\pm$0.26} & \underline{6.25\textsubscript{$\pm$0.47}} & 5.87\textsubscript{$\pm$0.26} & 5.48\textsubscript{$\pm$0.19} \\
        \bottomrule
    \end{tabular}
    \caption{CIR performance (\%) across \textit{three} seeds using \textbf{OpenCLIP} with ViT-B-32 (\texttt{laion2b\_s34b\_b79k}) with the same Qwen-generated modifiers.
    }
    \label{tab:openclip_perf}
\end{table}

\section{Supplementary Retrieval Examples}
\label{app:sub_examples}

\begin{figure}[!ht]
    \centering
    \includegraphics[width=\linewidth,keepaspectratio=true]{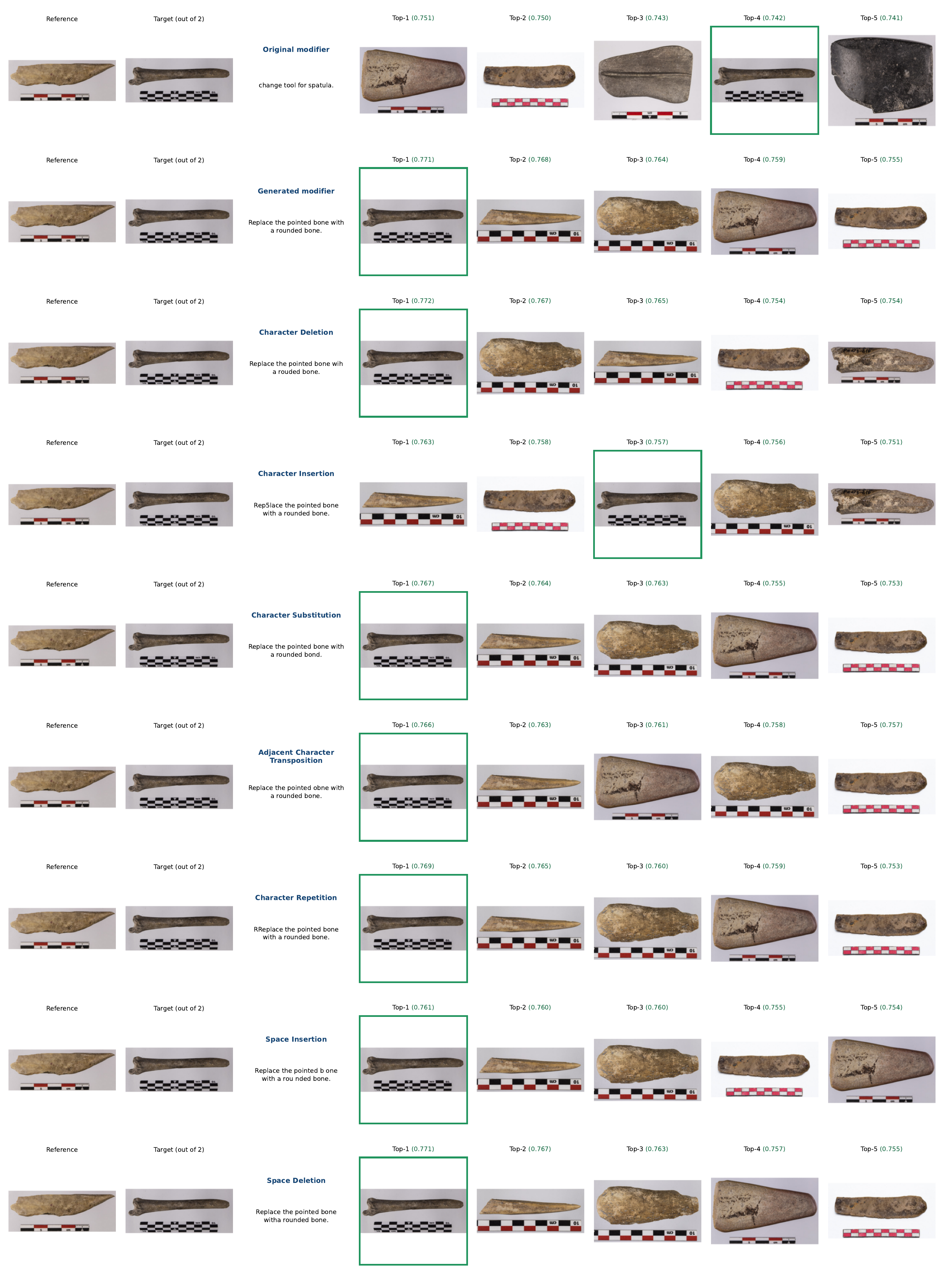}
    \caption{Top-five retrieved examples with \textbf{CLIP} using the reference image plus either Qwen-generated modifiers or their respective corruptions on \texttt{test\_id} split.
    }
    \label{fig:example_test_id_clip}
\end{figure}

\begin{figure}[!ht]
    \centering
    \includegraphics[width=\linewidth,keepaspectratio=true]{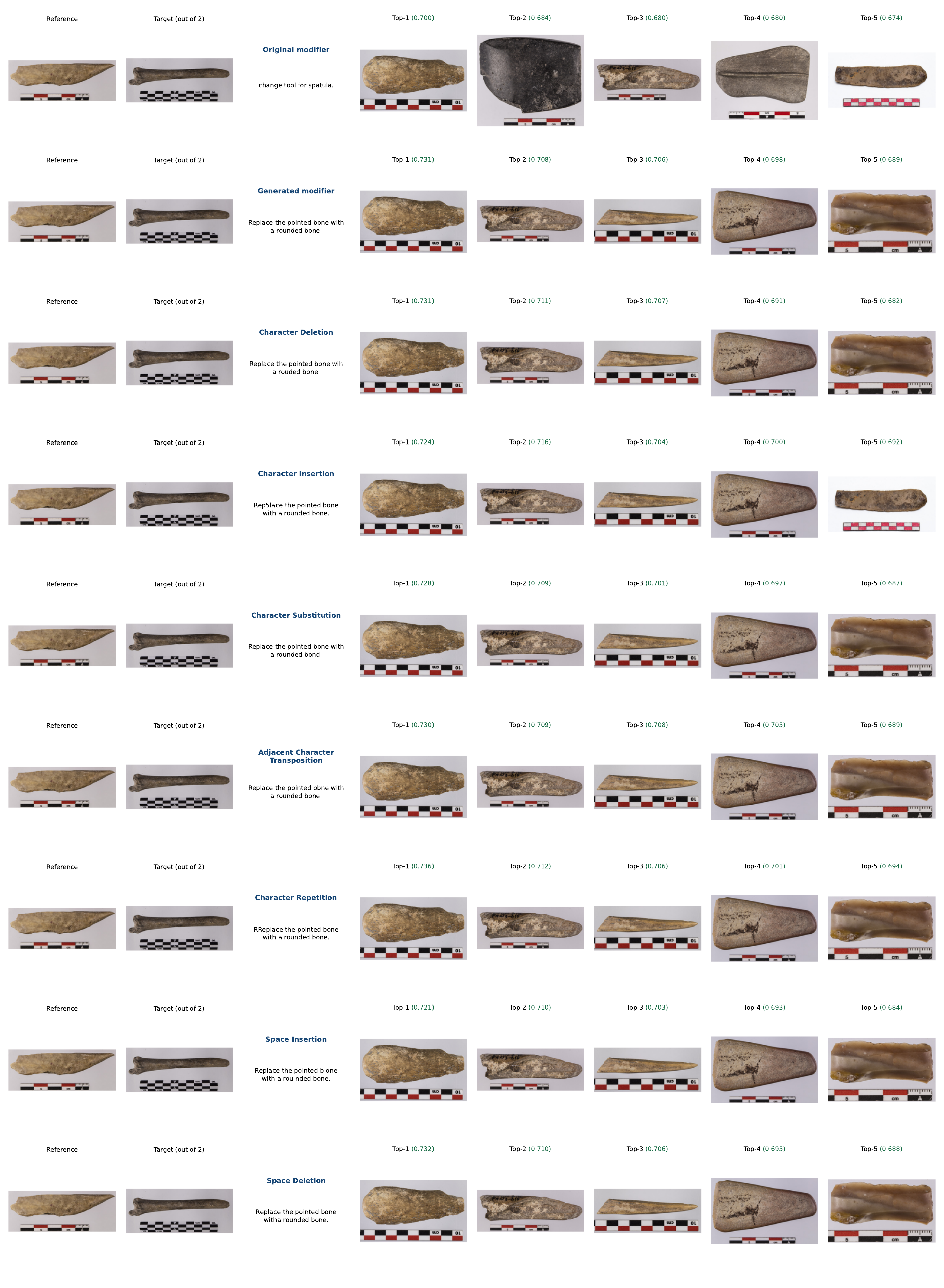}
    \caption{Top-five retrieved examples with \textbf{OpenCLIP} using the reference image plus either Qwen-generated modifiers or their respective corruptions on \texttt{test\_id} split. 
    No ground-truth targets are retrieved.
    }
    \label{fig:example_test_id_openclip}
\end{figure}

\begin{figure}[!ht]
    \centering
    \includegraphics[width=\linewidth,keepaspectratio=true]{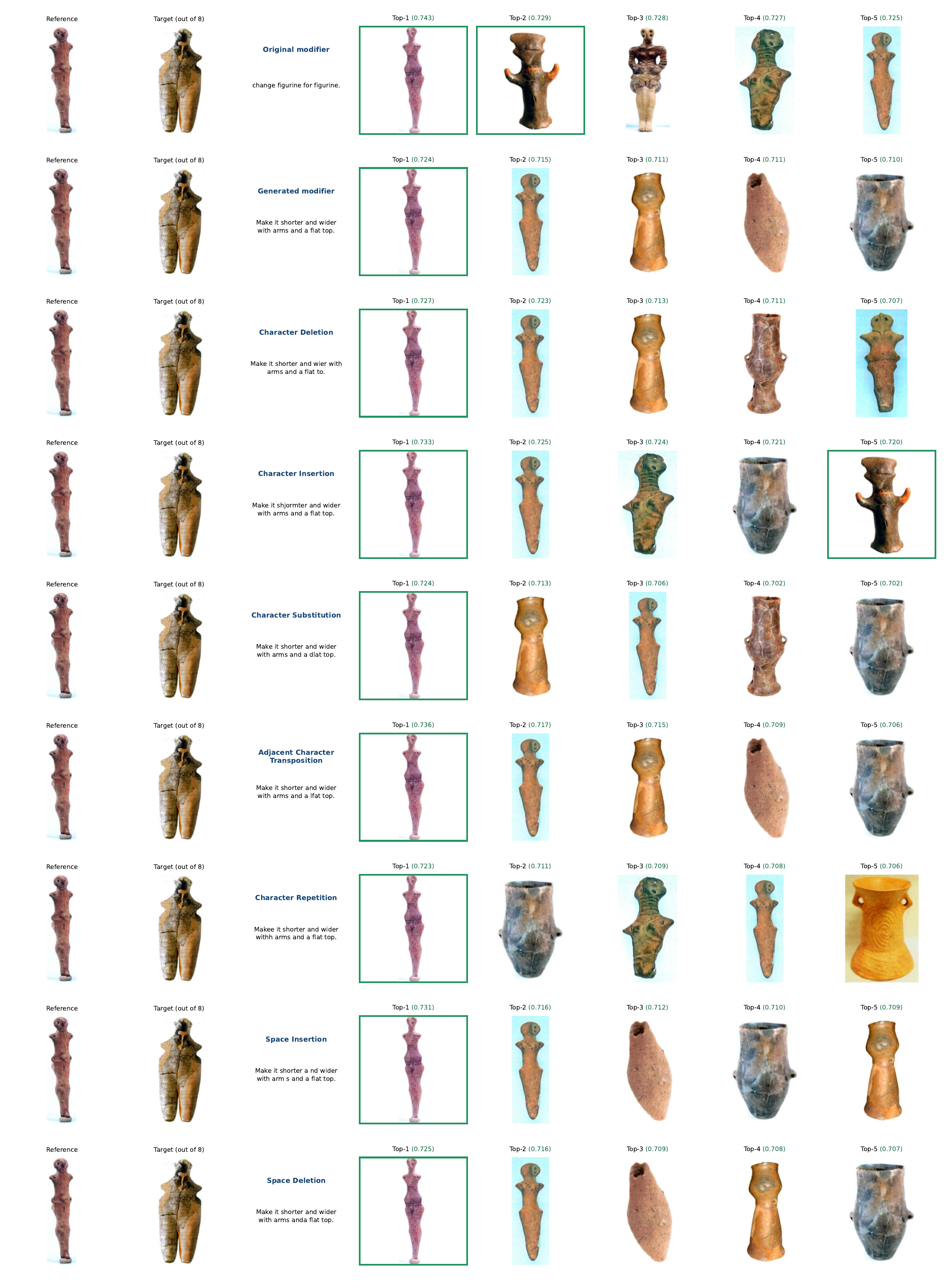}
    \caption{Top-five retrieved examples with \textbf{CLIP} using the reference image plus either Qwen-generated modifiers or their respective corruptions on \texttt{test\_ood} split.
    }
    \label{fig:example_test_ood_clip}
\end{figure}

\begin{figure}[!ht]
    \centering
    \includegraphics[width=\linewidth,keepaspectratio=true]{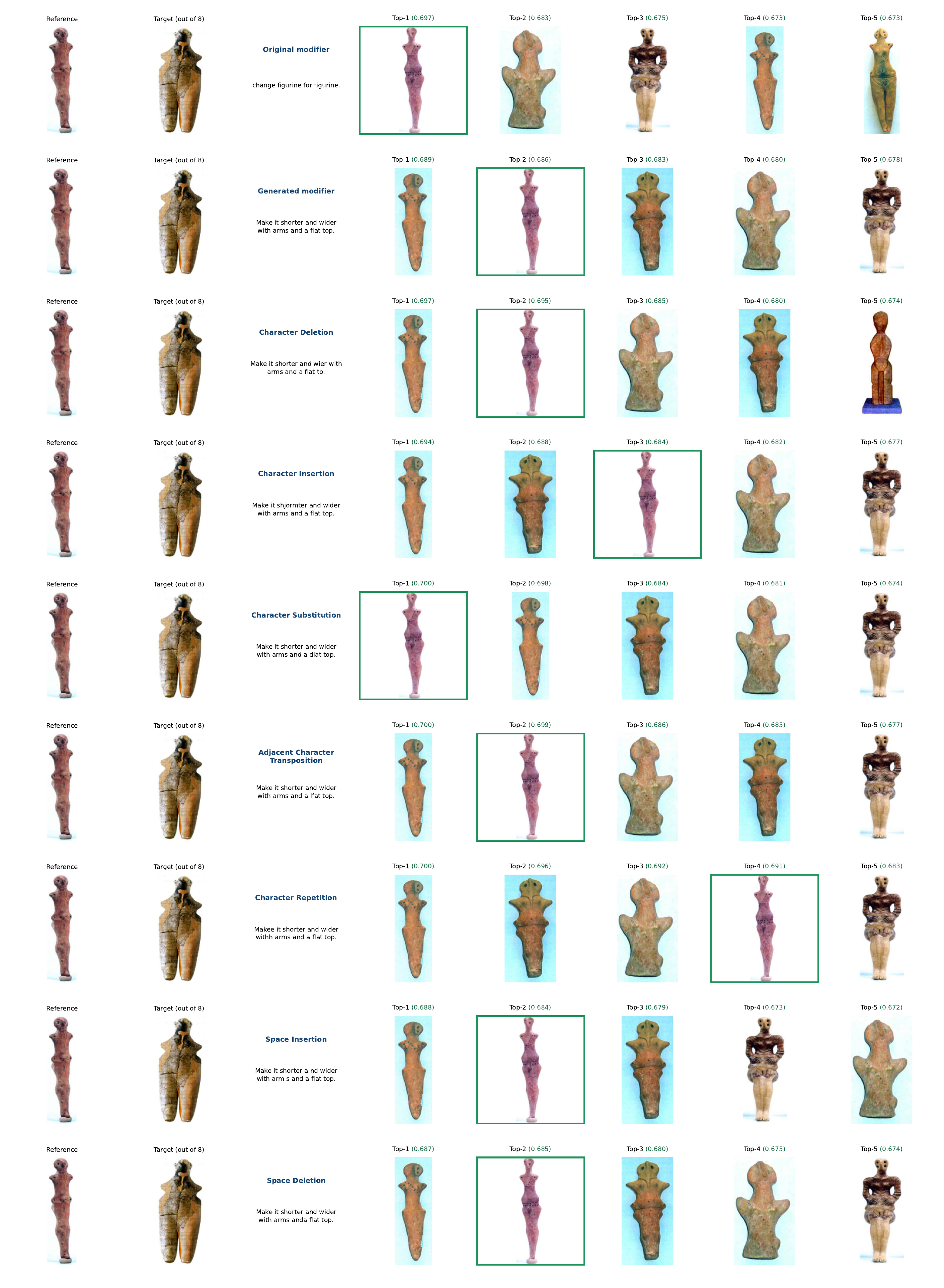}
    \caption{Top-five retrieved examples with \textbf{OpenCLIP} using the reference image plus either Qwen-generated modifiers or their respective corruptions on \texttt{test\_ood} split.
    }
    \label{fig:example_test_ood_openclip}
\end{figure}

\end{document}